\documentclass[journal=jctcce,manuscript=article]{achemso}
\setkeys{acs}{doi = true,maxauthors=0}

\usepackage{chemformula}
\usepackage[version=3]{mhchem} 
\usepackage{multirow}
\usepackage{placeins}
\usepackage{hyperref}
\usepackage{subcaption}
\usepackage{amsmath}
\usepackage{soul}
\usepackage{mhchem}
\usepackage{mciteplus}
\usepackage{makecell}
\usepackage{threeparttable}
\usepackage{enumitem}

\newcommand{\HNMR}{\textsuperscript{1}H }
\newcommand{\CNMR}{\textsuperscript{13}C }
\newcommand{\T}{\textit{T}\textsubscript{1} }

\author{Sarah Mross}
\affiliation{Laboratory of Engineering Thermodynamics (LTD), RPTU Kaiserslautern, Germany}
\alsoaffiliation{Laboratory of Advanced Spin Engineering ‑ Magnetic Resonance (LASE‑MR), RPTU Kaiserslautern, Germany}
\author{Bulat Gizatullin}
\affiliation{Magritek GmbH, Aachen, Germany}
\author{Billy Salgado}
\affiliation{Laboratory of Engineering Thermodynamics (LTD), RPTU Kaiserslautern, Germany}
\alsoaffiliation{Laboratory of Advanced Spin Engineering ‑ Magnetic Resonance (LASE‑MR), RPTU Kaiserslautern, Germany}
\author{Federico Casanova}
\affiliation{Magritek GmbH, Aachen, Germany}
\author{Hans Hasse}
\affiliation{Laboratory of Engineering Thermodynamics (LTD), RPTU Kaiserslautern, Germany}
\alsoaffiliation{Laboratory of Advanced Spin Engineering ‑ Magnetic Resonance (LASE‑MR), RPTU Kaiserslautern, Germany}
\author{Kerstin Münnemann}
\email{*kerstin.muennemann@rptu.de}
\affiliation{Laboratory of Engineering Thermodynamics (LTD), RPTU Kaiserslautern, Germany}
\alsoaffiliation{Laboratory of Advanced Spin Engineering ‑ Magnetic Resonance (LASE‑MR), RPTU Kaiserslautern, Germany}

\title{Accelerating NMR Experiments by Spatially Decoupled Paramagnetic Relaxation}


\begin{document}

\makeatletter
\setlength\acs@tocentry@height{6.00cm}
\setlength\acs@tocentry@width{10.50cm}
\makeatother
\renewcommand\tocentryname{For Table of Contents Use Only}
\newcounter{ChemFor}
\setcounter{ChemFor}{0} 

\pagebreak
\begin{abstract}
	Nuclear magnetic resonance (NMR) spectroscopy is inherently time-inefficient because most of the measurement time is spent on waiting for nuclear spins to return to equilibrium. This limitation is particularly severe for low-$\gamma$ nuclei such as \textsuperscript{13}C, where long spin-lattice relaxation times ($T_1$) require extended inter-scan delays and restrict sample throughput on high-cost instrumentation. Paramagnetic relaxation enhancement (PRE) can drastically shorten $T_1$ and inter-scan delays. However, conventional approaches based on homogeneously dissolved PRE agents compromise NMR line widths, contaminate samples, and prevent PRE agent reuse. 
	Here, we introduce a spatially decoupled PRE concept that overcomes these limitations by separating relaxation acceleration from signal detection. The PRE agent is immobilized in a fixed bed outside the detection region. After signal acquisition, the sample is shuttled (i.e. pumped) from the detection coil to the PRE chamber, where equilibrium polarization is rapidly restored before returning for the next scan. We demonstrate a nine-fold reduction in scan time for quantitative \CNMR NMR without loss of accuracy or spectral quality. Spatially decoupled PRE thus provides a general strategy to overcome the fundamental time constraint of NMR measurements, increasing throughput or, alternatively, sensitivity within a fixed experimental time by accumulation of additional scans.
\end{abstract}

\pagebreak
\section{Introduction}
Nuclear magnetic resonance (NMR) spectroscopy is time-consuming, primarily because of the lengthy inter-scan delays required for nuclear spins to restore equilibrium polarization between successive scans. 
The inter-scan delays are determined by the sample intrinsic spin-lattice relaxation time, \textit{T}\textsubscript{1} \cite{Kocman2019,Cai2006,Theillet2011}.
Therefore most of the precious measurement time of the expensive instruments is wasted. This is particularly problematic in NMR experiments that require a large number of scans, such as two-dimensional NMR experiments or the measurement of insensitive heteronuclei or diluted samples.

For example, \CNMR NMR experiments are very time-consuming due to the low gyromagnetic ratio of the \textsuperscript{13}C nucleus and its low natural abundance requiring accumulation of a high number of scans to achieve reasonable spectral quality (signal-to-noise ratio, SNR) \cite{Maekelae2010}. Additionally, the long $T_1$ times of \CNMR result in particularly long inter-scan delays \cite{Mareci1977,Pieters1989}. Nevertheless, \CNMR NMR spectroscopy is widely used due to the presence of carbon in most molecules and its high chemical shift dispersion, which results in information-rich spectra \cite{Pieters1989,Specht2023,Becker1972,Stothers1972}. 

Paramagnetic relaxation enhancement (PRE) provides a direct route to accelerate scan accumulation by reduction of $T_1$ times of basically all NMR-active nuclei \cite{Wood1993,Clore2009, Swartjes2022,Schork2022,Matei2015,Guthausen2015}. Typically, homogeneously dissolved PRE agents, such as metal ions\cite{Bara‐Estaun2023,Cai2006,Swartjes2022,Theillet2011,Guthausen2015,Venu2021} or stable free radicals \cite{Gillespie1997,Clore2009}, are used. In magnetic resonance imaging (MRI) dissolved PRE agents or dispersions of nanoparticulate PRE agents \cite{Schork2022,Malzahn2015} are often used as contrast agents \cite{Wood1993,Runge1983,Guthausen2015,Venu2021}. 
In NMR spectroscopy, however, the use of dissolved PRE agents remains limited for several reasons. Firstly, using PRE agents at high concentrations results in most efficient \T reduction, but also decreases the $T_2$ relaxation times. This results in broadening of the NMR lines, which must be avoided in high-resolution NMR spectroscopy \cite{Matei2015,Theillet2011,Kocman2019,Maekelae2010}. Secondly, the sample cannot be reused after the measurement because it is contaminated with the PRE agent. This is particularly problematic for precious samples, like biomolecules, that cannot be easily replenished \cite{Theillet2011,Kocman2019,Johnson2021,Kroncke2012}. Thirdly, the cost per NMR experiment is increased by the price of the PRE agents, which are typically discarded after the measurement because recovery from the sample is very labour-intensive \cite{Kocman2019,Kroncke2012}.

Consequently, approaches have been developed that avoid line broadening issues, primarily by relying on low PRE agent concentrations \cite{Cai2006, Bara‐Estaun2023,Heinrich2024}, however sample contamination and the restrictions to reuse the PRE agents remain as crucial factors \cite{Matei2015,Theillet2011,Kocman2019,Cai2006,Bara‐Estaun2023}.  
Therefore, attempts have been made to circumvent the disadvantages of homogeneously dissolved PRE agents by immobilizing the former on a fixed bed to realize a spatial separation between relaxation enhancement and NMR signal detection \cite{Fischer2003,Kircher2022,Kircher2023}. This approach eliminates line broadening in NMR experiments, even at very high concentrations of the PRE agent. Furthermore, it prevents sample contamination and allows the PRE agent to be recycled. The immobilized PRE agent must be designed to provide high radical loading to drastically reduce $T_1$; allow for efficient accessibility of the molecules to the radicals; and ensure chemical stability and compatibility with a wide range of solvents \cite{Kircher2022, Kircher2023}. Continuous-flow implementations of this technique have demonstrated substantial relaxation acceleration, but rely on large sample volumes \cite{Kircher2022,Kircher2023,Mross2026,Fischer2003}. 
Therefore, different approaches have been invented by Donovan et al. \cite{Donovan2009} and Romero et al. \cite{Romero2020} without the use of PRE:  the measurement time is reduced by a mechanical movement of the NMR sample tube in the magnetic field of a NMR spectrometer. Each scan is acquired in a different slice of the sample which shortens therefore the measurement time, but still more sample volume compared to a standard NMR measurement (0.5 mL) is needed which can be a disadvantage for precious samples.

\begin{figure}	
	\centering
	\includegraphics[width=0.5\textwidth]{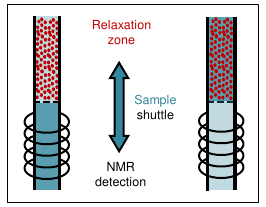}
	\caption{Schematic overview of the PRE shuttle concept. A defined sample volume (dark blue) is periodically shuttled between two spatially separated regions: an upper compartment containing an immobilized paramagnetic relaxation enhancement (PRE) agent (red dashed box) and the NMR detection compartment. Contact with the PRE agent accelerates spin-lattice relaxation time $T_1$, after which the sample is transferred to the NMR detection coil for spectral acquisition under stagnant (no-flow) conditions. The bidirectional arrow indicates the shuttling motion between relaxation and detection zones.}
	\label{Shuttle}
\end{figure}

We introduce for the first time spatially decoupled paramagnetic relaxation (called PRE shuttle throughout the manuscript) as a general strategy to overcome the intrinsic relaxation-time limitation of NMR measurements. In our approach, the PRE agent, which consists of stable free nitroxide radicals and provides more than $95 \%$ relaxation enhancement,\cite{Kircher2023,Kircher2022,Mross2026} is immobilized on controlled porous glass beads outside the detection region. The sample is then pumped (called shuttled throughout the manuscript) between the detection coil and a dedicated relaxation zone containing the immobilized PRE agent (Figure~\ref{Shuttle}).
Polarization recovery thus occurs in contact with the immobilized PRE agent, while signal acquisition under stopped flow takes place in its absence. This spatial separation allows strong relaxation acceleration without spectral degradation, sample contamination, or increased sample volume (as the sample is shuttled back and forward only 5 mL are necessary in the current implementation). The inter-scan delay is thereby decoupled from the native $T_1$ of the sample and instead governed by the time required for fluid-dynamic sample transfer and relaxation in the presence of the PRE agent.

However, a possible drawback of our method is that sample shuttling could induce convection during NMR detection, leading to line broadening and inaccuracies in diffusion-ordered spectroscopy (DOSY). Moreover, using a porous solid material to immobilize the PRE agent could result in chromatographic bias. For example, large molecules could accumulate in the pores, which would have a severe impact on sample composition and hinder quantitative analysis. 

In this work, we use a 90\,MHz Benchtop NMR spectrometer to demonstrate acceleration of NMR by the use of our immobilized PRE agent and the sample shuttle. First, we address the time saving aspect for a very challenging task: quantification by \CNMR NMR spectroscopy, before we discuss possible shortcomings like shuttle-induced convection or chromatographic bias. 
The accuracy and time saving of quantitative NMR spectroscopy were determined by \HNMR and \CNMR NMR of binary and ternary mixtures. DOSY-NMR experiments were performed to demonstrate the absence of shuttle-induced convection. To rule out chromatographic bias, complex samples such as wine and rapeseed oil, which consist of a wide variety of molecules with different molar masses, were investigated. Furthermore, it was carefully checked that peak intensities remain unaffected by the PRE shuttle.

\section{Results}

\subsection*{Acceleration of Quantitative NMR Measurements} 
Quantitative NMR requires complete recovery of equilibrium polarization between successive scans. Therefore, inter-scan delays of five to seven times the $T_1$ time must be used. For nuclei such as \textsuperscript{13}C this results in particularly long inter-scan delays of typically 120 s. Together with the requirement of multiple scan acquisition for \CNMR to achieve a sufficient SNR this results in very long measurement times and makes quantitative analysis particularly time-consuming.

We first evaluate the impact of the PRE shuttle during the inter-scan delay on time saving for quantitative measurements using a binary mixture of 2,6-lutidine (LD) and ethanol (EOH) with gravimetrically prepared composition (ground truth given in Table \ref{Quanti_Binary}). 

\begin{figure}[H]	
	\centering
	\includegraphics[width=1\textwidth]{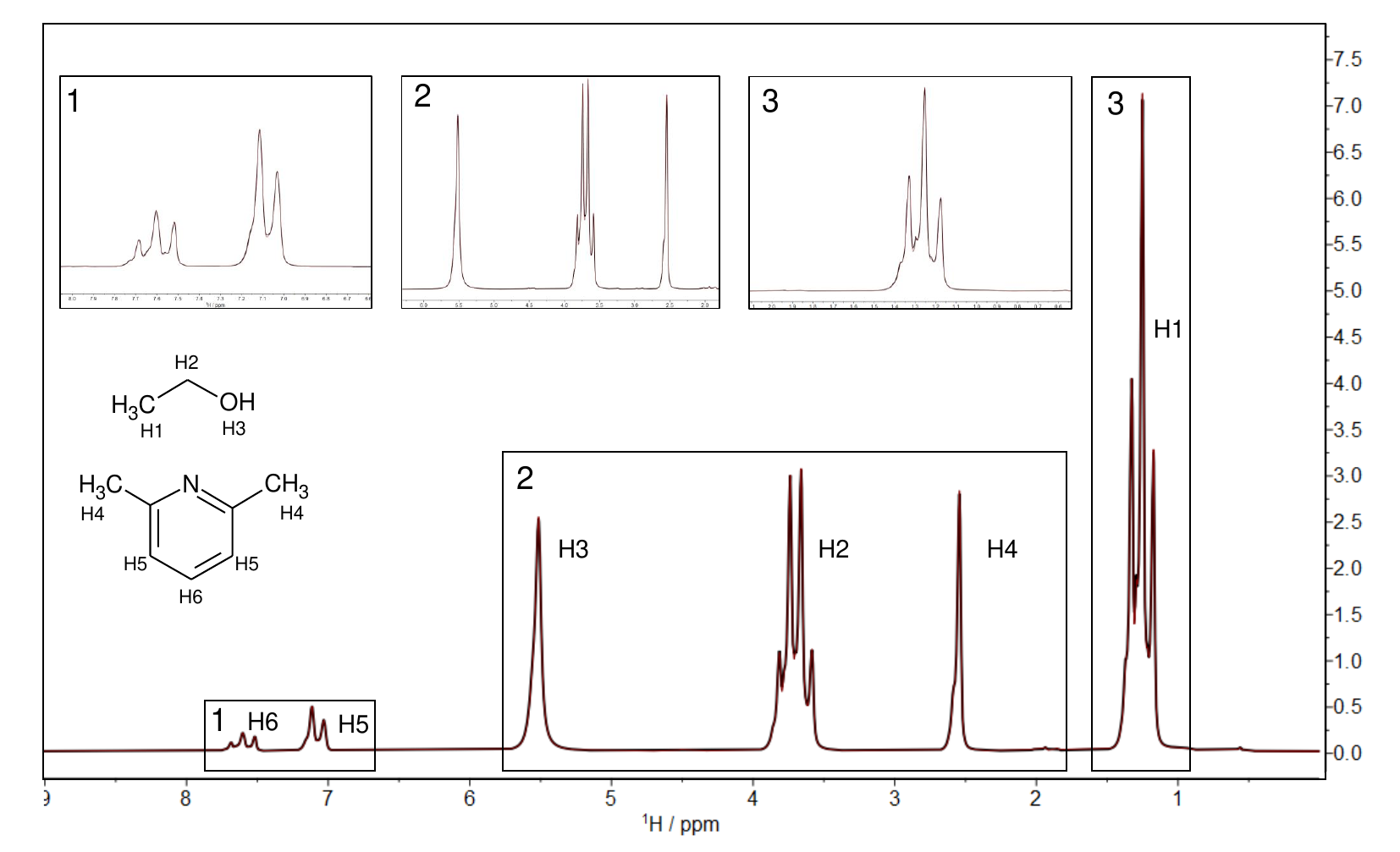}
	\caption{Comparison of \textsuperscript{1}H~NMR spectra acquired with and without  PRE shuttle. Superimposed \textsuperscript{1}H~NMR spectra of the binary mixture 2,6-lutidine (LD) and ethanol (EOH) recorded with (red) and without (black) PRE shuttle at 90~MHz with NS~=~8.}
	\label{1H_binary}
\end{figure}

For \HNMR NMR (number of scans NS = 8), only a modest reduction in total measurement time was observed (1\,min 58\,s vs. 2\,min 24\,s; Table~\ref{Quanti_Binary}), consistent with the relatively short native $T_1$ times of the protons in this mixture (see Supporting Information Table S2). Importantly, the spectra obtained with and without shuttling are indistinguishable in terms of line width and peak intensity (Figure~\ref{1H_binary}), and the mole fractions determined by NMR agree with the gravimetric ground truth (Table~\ref{Quanti_Binary}) within experimental uncertainty. Thus, shuttling does not compromise spectral integrity or quantitative accuracy.

The benefit of the PRE shuttle is substantially greater for \CNMR NMR. Using NS = 128, the PRE shuttle reduces the total measurement time from 4\,h 14\,min to 29\,min (Table \ref{Quanti_Binary}), corresponding to an approximately nine-fold acceleration. Despite this drastic reduction, quantitative results remain fully consistent with the ground truth and with the reference measurement. No line broadening or intensity distortion is observed in the \CNMR NMR spectra (Supporting Information Figure S1). These results demonstrate that the governing timescale of quantitative \CNMR NMR depends no longer on the nucleus intrinsic spin-lattice relaxation time (see Supporting Information Table S2) but on the much shorter fluid-mechanical shuttle time, without loss of accuracy. Our approach enables faster quantitative NMR experiments, and thus higher sample throughput, or more signal averaging in the same time, improving the accuracy of quantification and limit of detection of NMR.

\begin{table}[H]
	\caption{Quantification of a binary mixture of 2,6-lutidine (LD) + ethanol (EOH). Comparison of compositions determined by \textsuperscript{1}H and \textsuperscript{13}C NMR spectroscopy with and without PRE shuttle and the gravimetrically determined ground truth.}
	\label{Quanti_Binary}
	\begin{tabular}{l|ccccc}
		\hline
		PRE shuttle & Nucleus & NS & Duration & $x_{\text{LD}}$ / mol mol\textsuperscript{-1} &  $x_{\text{EOH}}$ / mol mol\textsuperscript{-1}  \\ \hline
		With & \HNMR & 8 & 1\,min 58\,s & 0.100 ($\pm0.000$) & 0.900 ($\pm0.000$)  \\
		Without &   &  & 2\,min 24\,s & 0.099 ($\pm0.000$)  & 0.901 ($\pm0.000$) \\
		With & \CNMR  & 128 & 0\,h 29\,min & 0.097 ($\pm0.012$) & 0.903 ($\pm0.007$) \\
		Without &  &  & 4\,h 14\,min & 0.095 ($\pm0.013$) & 0.905 ($\pm0.007$) \\ \hline
		Ground truth &  &  &  & 0.100 & 0.900  \\
		\hline
	\end{tabular}
\end{table}

To further probe performance under demanding conditions, a ternary mixture of ibuprofen (IBU), tert-butylhydroquinone (TBHQ), and 2-propanol (POH) was investigated. In this system, quantitative analysis by \HNMR NMR is not feasible due to severe signal overlap, so quantification must rely on \CNMR NMR. The analytes IBU and TBHQ are present at low concentrations. As a result, a large number of scans is required to achieve sufficient SNR. 

\begin{figure}[H]	
	\includegraphics[width=1\textwidth]{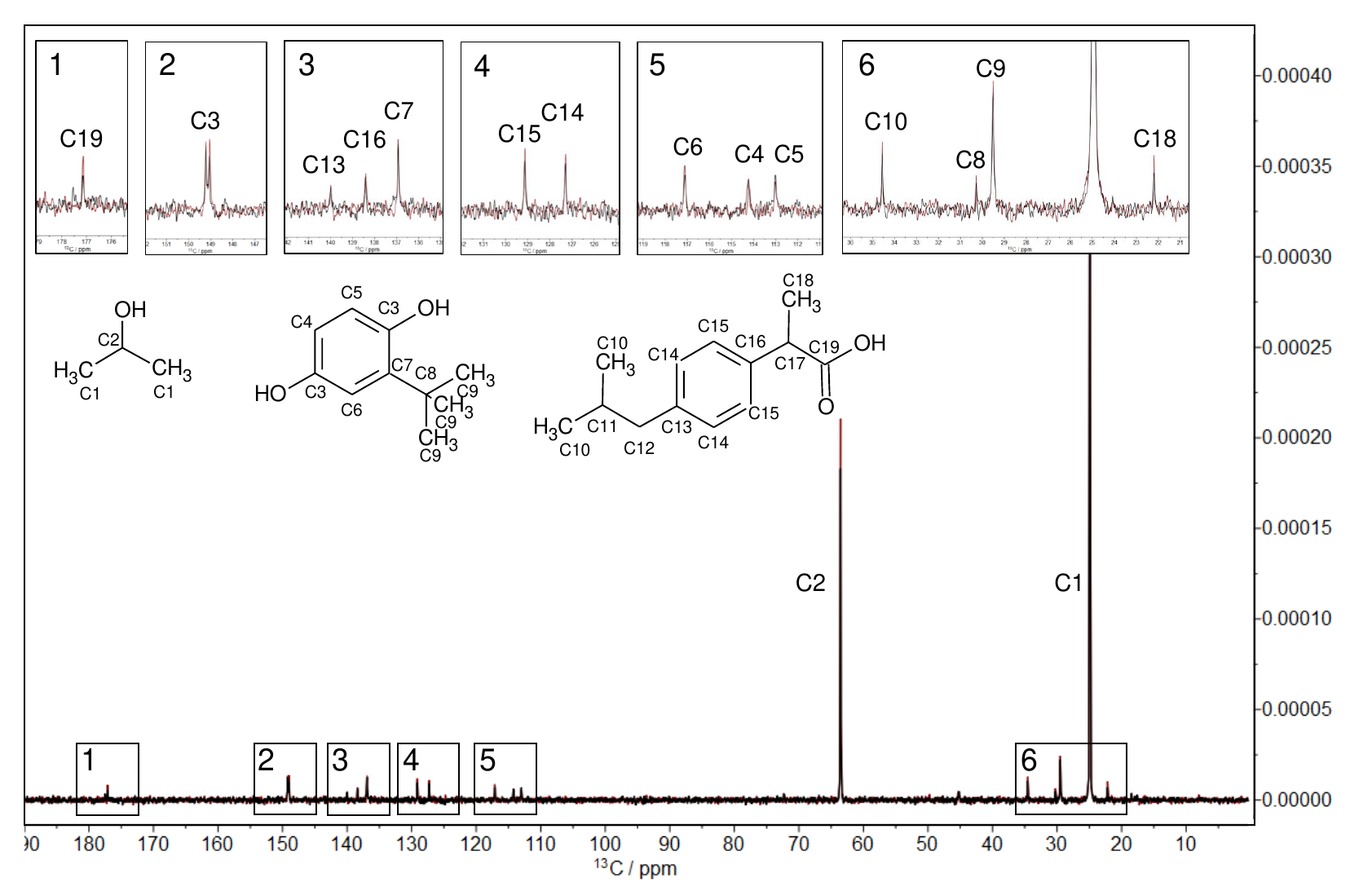}
	\caption{Comparison of \textsuperscript{13}C~NMR spectra acquired with and without  PRE shuttle. Superimposed \textsuperscript{13}C~NMR spectra of the ternary mixture ibuprofen (IBU) + tert-butylhydroquinone (TBHQ) + 2-propanol (POH) recorded with (red) and without (black) PRE shuttle at 90~MHz with NS~=~2048.}
	\label{13C_Ternary}
\end{figure}

For NS = 2048, the PRE shuttle reduces the measurement time from 68\,h 14\,min to 7\,h 51\,min, corresponding to an approximately nine-fold acceleration, while maintaining agreement with the gravimetric ground truth within experimental uncertainty (Table \ref{Quanti_Ternary}). Increasing NS to 4096 yields the same acceleration factor, again without detectable bias. Representative \CNMR NMR spectra (Figure \ref{13C_Ternary}) show no evidence of line broadening or spectral distortion. The accelerated measurements therefore preserve both quantitative accuracy and spectral quality, even for low-concentration components in complex mixtures. This is very important because long NMR experiments (e.g. several days) do not only prohibit the use of the spectrometer for other experiments or users but could also be affected by possible instabilities in the hardware of the NMR spectrometer.

Thus, these results demonstrate that spatially decoupled paramagnetic relaxation enables substantial acceleration of quantitative NMR measurements - most prominently for nuclei with long native $T_1$ - while maintaining full quantitative reliability and spectral integrity.

\begin{table}[H]
	\caption{Quantification of a ternary mixture of ibuprofen~(IBU) + tert-butylhydroquinone (TBHQ) + 2-propanol~(POH). Comparison of compositions determined by \textsuperscript{1}H and \textsuperscript{13}C NMR spectroscopy with and without PRE shuttle and the gravimetrically determined ground truth.}
	\label{Quanti_Ternary}
	\begin{tabular}{l|ccccc}
		\hline
		PRE shuttle & NS & Duration  & $x_{\text{IBU}}$  &  $x_{\text{TBHQ}}$ & $x_{\text{POH}}$  \\
		& & & / mol mol\textsuperscript{-1} & / mol mol\textsuperscript{-1} & / mol mol\textsuperscript{-1} \\ \hline
		With & 2048 & 7\,h 51\,min &  0.026 ($\pm0.007$) & 0.048 ($\pm0.007$) & 0.926 ($\pm0.010$) \\
		Without & & 68\,h 14\,min & 0.024 ($\pm0.005$) & 0.053 ($\pm0.007$) & 0.922 ($\pm0.009$) \\
		With & 4096 & 15\,h 42\,min & 0.026 ($\pm0.005$) & 0.047 ($\pm0.005$) & 0.927 ($\pm0.006$) \\
		Without & & 136\,h 30\,min & 0.022 ($\pm0.004$) & 0.049 ($\pm0.005$) & 0.930 ($\pm0.005$) \\ \hline
		Ground truth &  &  & 0.025 & 0.050 & 0.925 \\
		\hline
	\end{tabular}
\end{table}

\subsection*{Absence of Shuttle-Induced Convection}
Convection in the sample during NMR scan acquisition must be avoided for several reasons. Even weak residual flow can (i) broaden spectral lines \cite{Janovick2025,OosthoekdeVries2017,Hall2016}, (ii) introduce additional dephasing in 2D experiments such as $T_2$ measurements, which can produce incorrect results,  and (iii) lead to systematic errors in pulsed-field-gradient (PFG) and diffusion-ordered spectroscopy (DOSY) experiments, where convection results in artificially increased self-diffusion coefficients \cite{Thomlinson2022}.

Since our approach involves repeated fluid-mechanical transport of the sample during each inter-scan delay, it is essential to verify that the shuttle motion does not induce residual convection during signal acquisition.

To address this question, we performed \HNMR and \CNMR DOSY-NMR (PGSTE, pulsed field gradients with a stimulated echo) measurements. The objective was twofold: (i) to detect convection effects induced by the shuttle and (ii) to assess possible time savings in DOSY experiments. The NMR measurements were carried out with 1,4-dioxane (DIOX) at 299.65\,K. The resulting self-diffusion coefficients, averaged over three independent measurements, are summarized in Table \ref{DOSY}.

\begin{table}[H]
	\caption{Absence of shuttle-induced convection. Comparison of self-diffusion coefficients of 1,4-dioxane (DIOX) determined by \textsuperscript{1}H and \textsuperscript{13}C NMR measurements at 299.65~K with and without PRE shuttle and with literature data.}
	\label{DOSY}
	\begin{threeparttable}
	\begin{tabular}{l|cccc}
		\hline
		PRE shuttle & Nucleus & NS & Duration &  $D_{\text{DIOX}}$ / $10^{-9}$ m\textsuperscript{2} s\textsuperscript{-1}    \\ \hline
		With & \HNMR & 16 & 0\,h 31\,min & 1.097 ($\pm 0.001$)   \\
		Without &   &  & 1\,h 04\,min & 1.125  ($\pm 0.003$) \\
		With & \CNMR  & 128 & 3\,h 56\,min & 1.087  ($\pm 0.060$)\\
		Without &  &  & 28\,h 25\,min & 1.150 ($\pm 0.040$) \\ \hline
		Literature \cite{Holz2000} &  &  &  & 1.089\tnote{*} \\
		\hline
	\end{tabular}
	\begin{tablenotes}
	\footnotesize
	\item[*] Taken at 298.15 K.
	\end{tablenotes}
	\end{threeparttable}
\end{table}

For both nuclei, the self-diffusion coefficients obtained with and without PRE shuttle agree within experimental uncertainty. The values measured with the PRE shuttle are slightly lower than those of the reference experiments without shuttle. In the presence of convection, the opposite trend would be expected, namely artificially increased self-diffusion coefficients. Comparison with literature data \cite{Holz2000} also shows good agreement for all measurements. Taken together, these results indicate that shuttle-induced convection is not detectable under the present conditions.

As in the quantitative experiments discussed above, the PRE shuttle significantly reduces scan accumulation time, particularly for \CNMR DOSY measurements (reduction by approximately a factor of seven under the present conditions), without compromising the accuracy of the self-diffusion coefficients.

\subsection*{Absence of Chromatographic Bias}
To assess whether contact with the porous PRE agent introduces chromatographic separation, samples were shuttled 100 times between the PRE agent and the detection cell. To this end, two complex samples were examined: wine as a representative aqueous system (analyzed by \HNMR NMR) and rapeseed oil as a representative organic system (analyzed by \CNMR NMR). As only the chromatographic effect was investigated in these experiments, the measurement time was not reduced by the PRE shuttle (for details see Methods). The spectra (Supporting Information: Figures S2 and S3) show no significant differences before and after shuttling, indicating that no measurable chromatographic bias is introduced. This is consistent with previous studies by our group\cite{Kircher2023,Mross2026}, which likewise found no evidence of retention or separation effects for the PRE agent used here. However, for new sample systems, we recommend performing a simple control experiment involving a comparison of spectra before and after repeated shuttling.
Pay particular attention to any changes in peak areas, line widths, chemical shifts and new signals that may appear. The pore size of the PRE agent used (30\,nm) is bigger than that is normally used in HPLC columns for example, which prevents chromatographic separation.

\section{Discussion}
Accelerating NMR with spatially decoupled paramagnetic relaxation can be achieved by using an immobilized PRE agent in combination with a sample shuttle between successive scans. 
The effective inter-scan delay depends no longer on the nuclei intrinsic spin-lattice relaxation time $T_1$ but on the combination of the drastically shortened $T_1$ time by paramagnetic relaxation and the fluid-mechanical shuttle time.
In this approach, the drawbacks of homogeneously dissolved PRE agents are overcome by separating the PRE agent from the NMR detection preventing line broadening and enabling reuse of the sample and the PRE agent.

The experiments demonstrate that this architectural decoupling enables substantial acceleration of quantitative NMR - most prominently for \textsuperscript{13}C, where measurement times were reduced by approximately one order of magnitude - while fully preserving spectral integrity and quantitative accuracy. Control experiments further show that neither convection during acquisition nor chromatographic bias induced by contact with the PRE agent is detectable under the present conditions. This approach therefore shifts the limiting timescale of NMR experiments without introducing systematic errors.

Beyond the specific demonstrations presented here, the concept is general. Since it targets spin-lattice relaxation times rather than a specific pulse sequence, the PRE shuttle can in principle be applied to any type of NMR spectrometer and, most importantly, for all types of NMR experiments and for all NMR-active nuclei. It can be used either to increase sample throughput by shortening individual measurements or to enhance sensitivity by accumulating more scans within a fixed total experimental time. The required hardware modifications are modest and cost-efficient, making the approach compatible with benchtop and high-field instruments alike. Future work will focus on optimizing the fluid-mechanical shuttling process to further reduce the sample volume, inter-scan delays, implementation of the PRE shuttle for high-field NMR and on extending the method to nuclei with even longer native $T_1$ times, such as \textsuperscript{7}Li or \textsuperscript{29}Si.
Our PRE agent is highly suitable for use in high-field NMR due to its preferential molecular design, which reduces molecular tumbling, and its high radical loading. The PRE efficiency at 9.34 T was measured to be over 98$\%$ for \textsuperscript{1}H.
Spatially decoupled PRE offers a route toward fundamentally more efficient utilization of NMR measurement time.

\section{Methods}

\subsection*{Experimental Setup} 
\begin{figure}	
	\centering
	\includegraphics[width=0.65\textwidth]{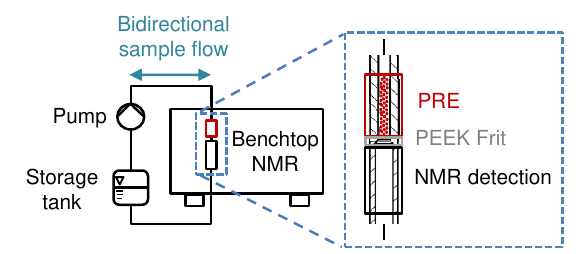}
	\caption{Schematic overview of the PRE shuttle setup. Experimental setup for stopped-flow NMR measurements in a benchtop NMR spectrometer with bidirectional PRE shuttle.}
	\label{Setup}
\end{figure}

The synthesis of the immobilized PRE agent, which consists of the stable nitroxide radical TEMPO (2,2,6,6-tetramethylpiperidin-1-oxyl) covalently attached to controlled porous glasses, is shown in our previous works\cite{Kircher2022,Kircher2023}, where also its stability in different solvents and under acidic conditions is discussed.
In this work, the same custom-built PEEK flow cell for NMR detection with spatially decoupled PRE agent was used as in our previous work \cite{Mross2026}, see Figure \ref{Setup}. The flow cell is divided into two parts by a PEEK frit: the upper chamber contains the immobilized PRE agent, the bottom chamber is placed in the center of the NMR coil for signal acquisition.

The sample is shuttled between successive scans from the detection part, where it is measured at rest, to the relaxation zone containing the immobilized PRE agent using a peristaltic pump (Longer, model BT-100 2J).
The pump setting was adjusted to 30 rpm. The corresponding volumetric flow rate was determined in calibration experiments and is 2.7 mL\,min\textsuperscript{-1}, corresponding to a flow velocity of 0.64\,cm\,s\textsuperscript{-1} in the detection chamber (inner diameter = 3\,mm).
One shuttle loop is composed as follows: (i) 4\,s forward transport (detection $\rightarrow$ PRE chamber), (ii) 1\,s stop, (iii) 4\,s reverse transport (PRE chamber $\rightarrow$ detection) and (iv) 1\,s stop prior to signal acquisition to prevent convection.

This results in a shuttle time (one loop) of 10.3 s per scan, including 0.3\,s for internal software communication. The shuttle time does not include the duration of the NMR pulse sequence. Therefore, the total measurement time of each scan (including shuttle time and NMR pulse sequence) is given in Table S1 in the Supporting Information. Signal acquisition was performed exclusively under stopped-flow conditions. The present shuttle protocol was selected to ensure complete exchange of the sample between the two chambers while suppressing residual convection prior to signal acquisition. 

The total sample volume is approx. 5.0 mL from which approx. 0.014 and 0.106\,mL are the volumes of the PRE agent chamber and detection chamber, respectively; the remaining sample volume is used for the PEEK capillaries (approx. 0.36 mL) connected to the pump and the storage tank (approx. 4.5 mL). The experimental setup and timing is so far not optimized for minimal volume and minimal shuttle times. Further reduction of transport (PEEK capillaries) and storage volume appears technically feasible and would directly translate into additional acceleration of NMR measurements and be comparable to the volume to standard NMR sample tubes (0.5 mL).

\subsection*{NMR Measurements}
All NMR experiments were conducted with a 90 MHz benchtop NMR spectrometer (Spinsolve MultiX, Magritek). 
In PRE shuttle experiments, the shuttle loop was executed during each inter-scan delay. Thus, relaxation acceleration occurred during sample contact with the immobilized PRE agent, while signal acquisition was performed under stopped-flow conditions. 
To evaluate the time saving and accuracy of quantitative NMR analysis, \HNMR and \CNMR NMR measurements with and without PRE shuttle during the inter-scan delay were performed. \HNMR and \CNMR DOSY-NMR (PGSTE, pulsed field gradients with a stimulated echo) measurements were conducted to evaluate the presence of convection caused by the shuttle during NMR detection as well as the acceleration of DOSY. Standard \HNMR and \CNMR NMR measurements before and after passing the sample 100 times through the PRE agent were performed to evaluate the presence of shuttle-induced chromatographic bias.
Detailed pulse sequence parameters are provided in the Supporting Information (Table S1). Reference measurements were acquired without sample shuttling during the inter-scan delay.

For the assessment of chromatographic bias, reference spectra were first acquired after pumping the sample directly into the detection chamber without prior contact with the PRE agent. Subsequently, the sample was shuttled 100 times between detection and relaxation zone before re-measurement under identical NMR conditions. As this experiment was not focused on the optimization of temporal efficiency, but only on ruling out chromatographic separation, the time saving has not been investigated here. \HNMR spectra of wine were recorded using water suppression (WET SUP pulse sequence, as implemented in the Magritek standard software). 

Unless stated otherwise, NMR experiments were carried out using the Spinsolve Expert software. All spectra were processed in MNova (Mestrelab Research) using manual phase correction and baseline correction. Apodization (1 Hz line broadening) was applied only to \CNMR NMR spectra.

\subsection*{Uncertainty Analysis}

The experimental uncertainty of the mole fraction $\delta x_i$ was determined by standard error propagation.
The uncertainty of the peak area $\Delta A_i$ was estimated using the signal-to-noise ratio SNR, see Eq.\,(\ref{eq:Error}):
\begin{equation}
	\Delta A_i = \frac{A_i}{\mathrm{SNR}}
	\label{eq:Error}
\end{equation}

For the determination of the self-diffusion coefficients $D_i$, three replicate measurements were performed. The reported value of $D_i$ corresponds to the arithmetic mean, and the associated uncertainty $\delta D_i$ is given as the standard deviation of the three measurements.

\subsection*{Chemicals and Sample Preparation} 
tert-Butylhydroquinone (TBHQ, $\geq 97.0 \%$), 1,4-dioxane (DIOX, $\geq 99.8 \%$), ethanol (EOH, $\geq 99.9 \%$), 2,6-lutidine (LD, $\geq 99.0 \%$) and 2-propanol (POH, $\geq 99.8 \%$) were obtained from Sigma-Aldrich. \textit{n}-Hexane (HEX, $\geq 95.0 \%$) was purchased from VWR and ibuprofene (IBU, $> 97.0 \%$) from TCI. Rosé wine (2022 Portugieser Rosé dry, Schloss Friedelsheim GmbH) was used without further preparation. Cold-pressed virgin rapeseed oil (VitaD'or) was diluted with 50 ma.$\%$ $n$-hexane to reduce the viscosity (for better flow properties for the shuttle). 
Binary and ternary mixtures were prepared gravimetrically using a laboratory balance (Mettler-Toledo XSR225DU) with an uncertainty of 10\textsuperscript{-5}\,g. The compositions of the binary and ternary mixtures are given in Table \ref{Quanti_Binary} and \ref{Quanti_Ternary}.





\pagebreak
\bibliography{Literature_ALL_1}

\section*{Acknowledgments}

\paragraph*{Funding:}
This work was supported by the German Research Foundation (DFG) under the Core Facility programme (INST 248/370-1) and the Collaborative Research Center SFB 1527 HyPERiON.
\paragraph*{Author contributions:}
Conceptualization (SM), Methodology (SM), Software (SM, BG), Validation (SM, BS), Formal analysis (SM, BS), Investigation (SM), Resources (FC, HH, KM), Data curation (SM), Writing - original draft (SM), Writing - review $\&$ editing (SM, BG, BS, FC, HH, KM), Visualization (SM), Supervision (KM), Project administration (SM, KM), Funding acquisition (KM).
\paragraph*{Competing interests:}
There are no competing interests to declare.
\paragraph*{Data, code and materials availability:}
No physical materials were generated in this work.
\end{document}


\makeatletter
\setlength\acs@tocentry@height{6.00cm}
\setlength\acs@tocentry@width{10.50cm}
\makeatother
\renewcommand\tocentryname{For Table of Contents Use Only}
\newcounter{ChemFor}
\setcounter{ChemFor}{0}

\pagebreak

\subsection*{NMR Measurement Parameter}

The parameters of the NMR experiments are given in Table \ref{NMRParameter}. The number of scans (NS) varied within each experiment and sample, and are reported in the main manuscript.

\begin{table}[H]
	\caption{Overview of the benchtop NMR measurement parameter.}
	\label{NMRParameter}
	\begin{tabular}{l c c c c c}
		\hline
		\multirow{2}{*}{\makecell[c]{Experiment}} & \multirow{2}{*}{Parameter} &  \multicolumn{2}{c}{Without PRE shuttle} & \multicolumn{2}{c}{With PRE shuttle}  \\	
		&           &  \HNMR NMR & \CNMR NMR & \HNMR NMR   & \CNMR NMR \\	\hline
		\multirow{2}{*}{Quantitative NMR} & Acquisition time  &  3.2\,s & 1.6\,s & 3.2\,s & 1.6\,s \\ 
		& Relaxation delay  & 25\,s  & 100\,s & 14.8\,s & 13.8\,s \\   
		\hline
		\multirow{5}{*}{Convection bias} & Acquisition time  &  3.2\,s & 1.2\,s & 3.2\,s & 1.2\,s \\ 
		& Relaxation delay  &  30\,s & 100\,s & 14.6\,s  & 13.8\,s \\                   
		& Diffusion time  & 0.05\,s & 0.05\,s & 0.05\,s & 0.05\,s \\
		& Gradient duration  & 0.002\,s & 0.008\,s & 0.002\,s & 0.008\,s \\
		& Gradient steps & 8 & 8 & 8 & 8 \\
		\hline	
		\multirow{2}{*}{\makecell[l]{Chromatographic \\ bias}} & Acquisition time &  3.2\,s & 1.6\,s & 3.2\,s & 1.6\,s \\ 
		& Relaxation delay  &  30\,s  & 60\,s & 30\,s & 60\,s  \\ 
		\hline		
	\end{tabular}
\end{table}

\subsection*{Relaxation Times $T_1$}

The $T_{1}$ measurements were performed with a 90~MHz Benchtop from Magritek using the inversion recovery experiment. The fit of the $T_{1}$ times was done with MATLAB. The results are the arithmetic values of three repeated measurements. For more details on the measurement see Kircher et al.\cite{Kircher2023}.
Table~\ref{T1_PRE_Shuttle} gives the \HNMR~and \CNMR~spin-lattice relaxation times of the pure solvents 1,4-dioxande (DIOX), ethanol (EOH) and 2-propanol (2-POH) without ($T_{1}^{0}$) and with ($T_{1}^{\mathrm{PRE}}$) the PRE agent.

\begin{table}[H]
	\caption{Relaxation times $T_1$ at 90~MHz. Overview of $T_1$ times of the pure solvents 1,4-dioxane (DIOX), ethanol (EOH) and 2-propanol (POH) measured without ($T_{1}^{0}$) and with the PRE agent ($T_{1}^{\mathrm{PRE}}$) and the corresponding PRE efficiency $E$.}
	\label{T1_PRE_Shuttle}
	\begin{tabular}{l l c c c}
		\hline
		Nucleus &  Component & $T_{1}^{0}$ / s  & $T_{1}^{\mathrm{PRE}}$ / s & $E$/ $\%$ \\	\hline
		\multirow{3}{*}{\HNMR} & DIOX (CH\textsubscript{2}) &  2.95 & 0.30 & 90  \\
		&   EOH (CH\textsubscript{3})  & 2.57   & 0.15 & 94 \\ 
		& POH  (CH\textsubscript{2}) &  2.05 & 0.10 & 95 \\ \hline
		\multirow{3}{*}{\CNMR}  & DIOX (CH\textsubscript{2}) & 10.03 & 0.95 &  90 \\		 
		& EOH (CH\textsubscript{2}) & 9.59 & 0.65 & 93 \\ 
		&  POH  (CH\textsubscript{2}) & 6.37 & 0.35 & 95 \\ \hline								
	\end{tabular}
	\end{table}

\subsection*{Quantitative \CNMR NMR (Spectra)}

\begin{figure}[H]	
	\centering
	\includegraphics[width=0.9\textwidth]{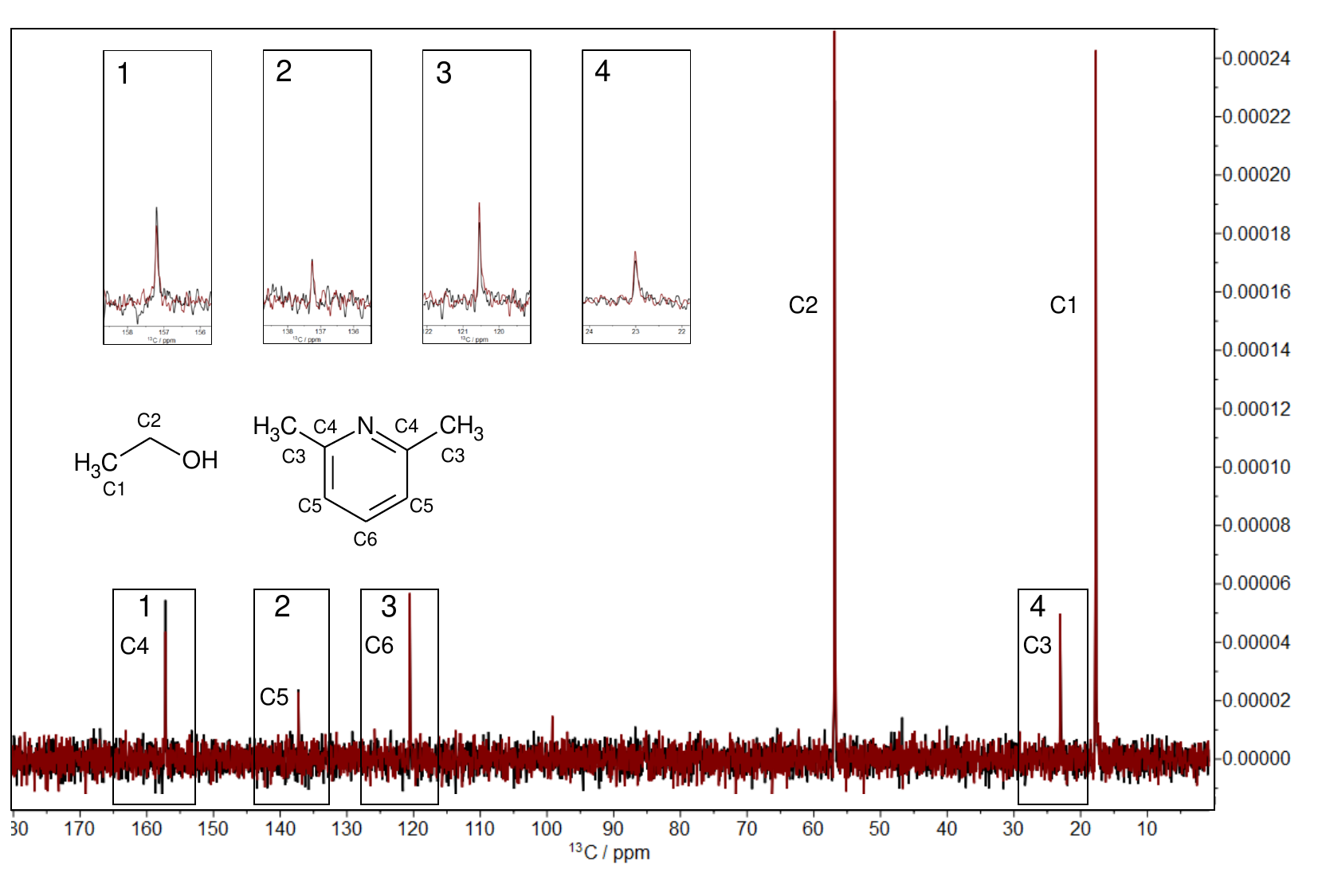}
	\caption{Comparison of \textsuperscript{13}C~NMR spectra acquired with and without  PRE shuttle. Superimposed \textsuperscript{13}C~NMR spectra of the binary mixture 2,6-lutidine (LD) + ethanol (EOH) recorded with (red) and without (black) PRE shuttle at 90~MHz with NS~=~128.}
	\label{13C_binary}
\end{figure}

Figure \ref{13C_binary} shows the \CNMR NMR spectra with peak assignment of the binary mixture LD\,+\,EOH with and without the PRE shuttle, which agree very well. The same results are present as for the \HNMR\,NMR spectra (see main part): the \CNMR NMR spectra without and with PRE shuttle once again show no difference.

\subsection*{Absence of Chromatographic Bias}

\begin{figure}[H]	
	\centering
	\includegraphics[width=0.9\textwidth]{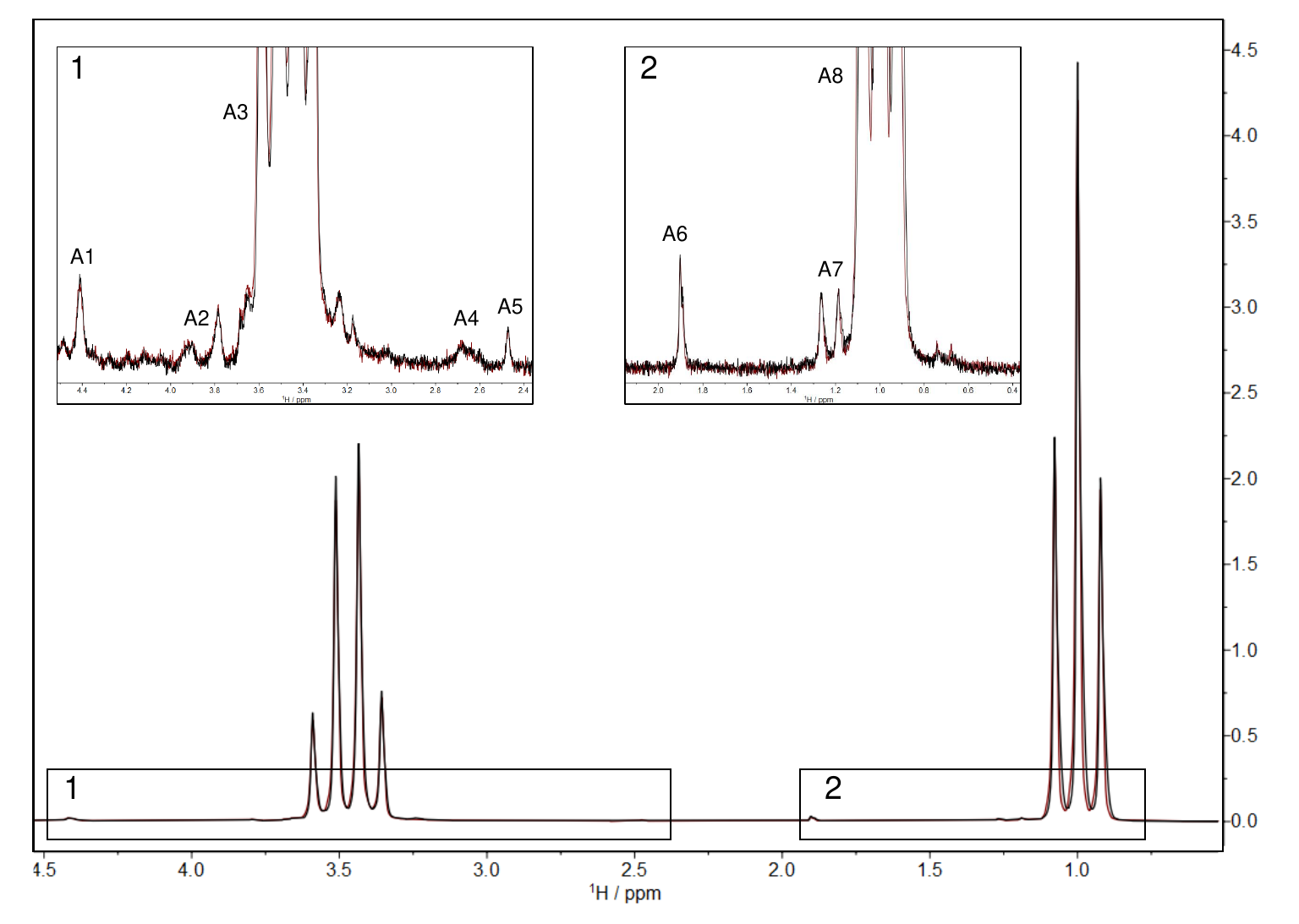}
	\caption{Comparison of \textsuperscript{1}H~NMR spectra acquired with and without  PRE shuttle. Superimposed \textsuperscript{1}H~NMR spectra of wine recorded before (black) and after (red) passsing the PRE agent 100 times at 90~MHz with NS~=~8.}
	\label{Wein}
\end{figure}

\begin{figure}[H]	
	\centering
	\includegraphics[width=0.95\textwidth]{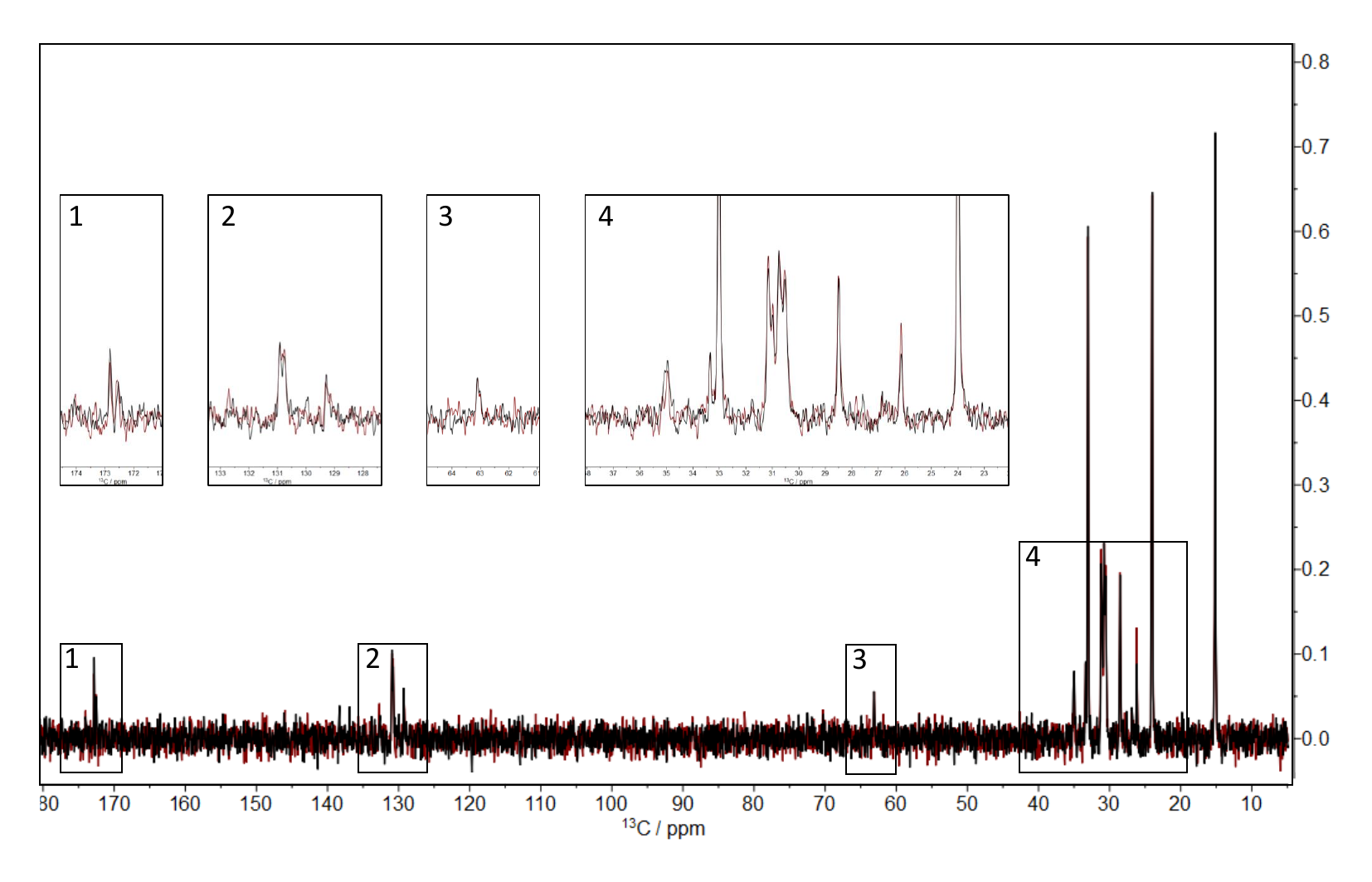}
	\caption{Comparison of \textsuperscript{13}C~NMR spectra acquired with and without  PRE shuttle. Superimposed \textsuperscript{13}C~NMR spectra of rapeseed oil in \textit{n}-hexane recorded before (black) and after (red) passing the PRE agent 100 times at 90~MHz with NS~=~256.}
	\label{Raps}
\end{figure}

Figure \ref{Wein} shows the \HNMR NMR spectra of the wine sample before and after passing the porous PRE agent 100 times.
Figure \ref{Raps} shows the \CNMR NMR spectra of rapseed oil + HEX, again before and after passing the porous PRE agent 100 times. The \HNMR and \CNMR NMR spectra indicate that no differences are observed between the spectra recorded before and after passing the PRE agent.

\bibliography{Literature_ALL_1}